\documentclass[11pt,a4paper]{article}

\usepackage[utf8]{inputenc}
\usepackage[T1]{fontenc}
\usepackage[english]{babel}
\usepackage{lmodern}
\usepackage{amsmath,amssymb,amsthm}
\usepackage{geometry}
\usepackage{authblk}
\usepackage[mathlines]{lineno}
\usepackage[numbers,sort&compress,round]{natbib}
\usepackage[colorlinks=true,citecolor=blue,linkcolor=blue,urlcolor=blue]{hyperref}

\newtheorem{corollary}{Corollary}
\newtheorem{proposition}{Proposition}

\title{\textbf{The geometry of behavioural invariance in representational alignment and drift}}
\author{David Miralles}
\affil{Universitat Ramon Llull, La Salle Campus Barcelona, Human-Environment Research (HER), Spain}
\date{}

\begin{document}

\maketitle
%\linenumbers

\selectlanguage{english}
\begin{abstract}
Measures of representational alignment quantify how similarly two systems represent the same stimuli. Yet two representations can be perfectly aligned according to one of these measures and still give rise to different responses. To understand what alignment tells us about behaviour, we must consider how each system uses its representations to respond. Here, we establish which geometric relationships between representations allow two systems to produce identical probabilities for every response in an identification task, including both correct responses and confusions. We apply the same framework to an open question in neuroscience: how can behaviour remain stable when patterns of neural activity change over time? We treat representational drift as a problem of temporal alignment and describe how changes in representations redistribute response probabilities. Finally, we establish when a refitted readout can recover the original behaviour after a change in neural activity and when the original readout can compensate for the initial effects of drift. This distinction clarifies what successful refitting across sessions demonstrates: that the original behaviour can be recovered, not necessarily that it could have been maintained as drift began.
\end{abstract}

\noindent\textbf{Keywords}\quad representational drift $|$ behavioural invariance $|$ representational alignment $|$ choice models

%\section*{Significance Statement}
%A person may recognise just as many objects today as yesterday while confusing different objects. Even if every confusion remains equally likely, the neural activity behind those choices may have changed. We identify which distances between stimulus representations must be preserved to keep the entire pattern of choices stable. We also show why fitting a new decoder to later recordings can give a misleading impression of whether the original decoder could have adapted gradually. In some cases, an arbitrarily small change in activity requires an abrupt change in the decoder to recover the same choices. This distinction matters when interpreting stable performance across recording sessions.

\section*{Introduction}

Vision captures information in an entirely different way from touch \cite{masson2016visual}. Nevertheless, the internal representations of the two senses can converge to interpret reality in the same way. Representational alignment can occur across different modalities, across different individuals, and between humans and artificial systems~\cite{Sucholutsky2025}. We can also consider alignment between the representations of the same system at different times. Specifically, in neuroscience, neural activity associated with the same stimuli can change substantially over time while task performance remains stable. This change in representations is known as representational drift~\cite{Driscoll}. In this work, we address an open question that cuts across representational alignment: what relations must the internal representations of two systems satisfy for the systems to be behaviourally equivalent?

Geometric alignment between two representations does not, by itself, guarantee that the systems behave in the same way. Different alignment measures do not assess differences between representations in the same way. Some, such as linear centred kernel alignment (CKA), consider two representations to be perfectly aligned if they differ only by a uniform change of scale~\cite{KornblithEtAl2019Drift}. However, this change can alter response probabilities. Moreover, behaviour depends on how each system uses its representations: the readout determines which directions of neural activity contribute to the output and which do not~\cite{KaufmanEtAl2014}. To establish when alignment implies behavioural equivalence, we must specify both the information that the readout extracts from the representations and the rule that transforms this information into response probabilities.

The relationship between representational geometry and behaviour has a long history in mathematical psychology. Shepard's work relates distances between stimuli in a psychological space to their similarity and to probabilities of confusion and generalisation~\cite{Shepard1957,Shepard1987}. Luce's choice rule allows similarity values to be converted into response probabilities, taking the set of available alternatives into account~\cite{Luce1959Choice}. This approach is also present in Nosofsky's models, which link identification and categorisation to stimulus similarity and the attention paid to stimulus dimensions~\cite{Nosofsky1986}. These studies provide a basis for examining which relations between two representational configurations allow behaviour to be preserved.

Current research on representational alignment revisits this relationship between representation and behaviour through comparisons across systems. Sucholutsky et al.~\cite{Sucholutsky2025} identify the conditions under which similar representations give rise to similar behaviour as an open question. The Platonic representation hypothesis proposed by Huh et al.~\cite{pmlr-v235-huh24a} suggests that systems trained on different data and modalities may converge towards a shared representation of reality. In this direction, Balestriero and LeCun~\cite{BalestrieroLeCun2026} establish conditions under which certain predictive architectures learn representations that are equivalent up to an orthogonal transformation. Cheng et al.~\cite{ChengEtAl2026PlatosKey}, in turn, show that a rotation and a uniform change of scale allow representations to be transferred between language models to answer general knowledge questions. These advances motivate an explicit characterisation of the geometric relations that allow all response probabilities to be preserved in a task.

To address this question, we develop a framework that relates representational geometry, the readout and response probabilities in identification tasks involving a collection of stimuli. We consider complete behavioural equivalence, understood as the preservation of all probabilities of correct responses and confusions. This framework allows us to examine which geometric relations between representations are compatible with such equivalence.

The relationship between representations and behaviour is also central to the study of representational drift. If neural activity associated with the same stimuli changes over time, how can behaviour remain stable? Several studies have addressed this question from complementary perspectives. Gallego et al.~\cite{Gallego2020} show that, despite changes in neural recordings, latent population dynamics can remain stable and support consistent decoding of behaviour. Rule et al.~\cite{RuleEtAl2020} examine how much plasticity a readout requires to track changing representations. In subsequent work, Rule and O'Leary~\cite{RuleOLeary2022} show how Hebbian and homeostatic mechanisms can stabilise their readout. Zaid and Schaffer~\cite{ZaidSchaffer2026} show that preserved representational geometry can support adaptive decoding despite drift. This raises two questions: under what conditions can all response probabilities be preserved? And if a new readout can recover them after drift, does this imply that the original readout could have kept them unchanged to first order as drift began?

Comparing the representations of the same system at different times allows drift to be approached as a problem of temporal alignment. From this perspective, we study both the conditions that allow behaviour to remain stable and the changes in response probabilities as representations evolve. We also examine the role of readout adaptation, distinguishing between recovering the original behaviour after a change in neural activity and counteracting the initial effects of that change by adjusting the original readout. This approach connects representational alignment with the study of behavioural dynamics and adaptation to changing representations.

\section*{Results}

\subsection*{A geometric model of response probabilities}

Consider two systems, or a single system at two different times, performing an identification task on a collection $s_0,\ldots,s_m$ of $N=m+1$ stimuli, with response $i$ corresponding to the correct identification of stimulus $s_i$. We compare two configurations, labelled $\ell=1,2$, using the same stimuli and the same set of possible responses. These configurations arise from the neural activity generated when the systems interact with the stimuli. Let $x_i\in\mathbb R^n$ denote the population activity evoked by stimulus $i$ and $z_i\in\mathbb R^d$ its representation in the space used for choice. Each stimulus is represented by a single population activity pattern in each configuration; choice probabilities are specified directly rather than derived from trial-to-trial neural variability. We omit the configuration index when an expression applies to both. For a linear readout with weights $W\in\mathbb R^{n\times d}$,
\begin{equation}
 z_i=W^\top x_i.
\end{equation}

The relationship between readout geometry and response probabilities depends only on the outputs $z_i$ and applies to any mapping that produces them. We use the linearity assumption to characterise which changes in neural activity preserve behaviour under a fixed readout, and which can be compensated by adjusting its weights.

Similarity depends on Euclidean distance in readout space,
\begin{equation}
 d_{ij}=\|z_i-z_j\|_2.
\end{equation}

Let $K:[0,\infty)\to(0,1]$ be a strictly decreasing similarity function, with $K(0)=1$. Initially, the same $K$ applies to all pairs of readout representations in both configurations. Under the similarity-based identification model without differential response biases~\cite{Shepard1957,Nosofsky1986}, the probability of choosing response $j$ when presented with stimulus $i$ is
\begin{equation}
 p_{ij}=\frac{K(d_{ij})}{\displaystyle\sum_{k=0}^{m}K(d_{ik})}.
 \label{eq:probabilitats-normalitzades}
\end{equation}
Each row of $P=(p_{ij})$ gives the distribution of choices for one stimulus. The diagonal entry $p_{ii}$ gives the probability of a correct response. Each off-diagonal entry depends on the similarity of a particular pair and, through the denominator, on the competing alternatives. We say that the two representational configurations are behaviourally invariant if they produce the same probability for every response to every stimulus,
\begin{equation}
 p_{ij}^{(1)}=p_{ij}^{(2)}\qquad\text{for all }i,j.
 \label{eq:def-invariancia-conductual}
\end{equation}
In general, agreement on the diagonal alone leaves open how errors are distributed among the remaining alternatives.

\subsection*{Behavioural invariance and readout geometry}

Since $d_{ii}=0$ and $K(0)=1$,
\begin{equation}
 p_{ii}=\frac{1}{\displaystyle\sum_{k=0}^{m}K(d_{ik})}.
\end{equation}
Taking the ratio of two probabilities in the same row cancels the normalising factor in the Luce rule~\cite{Luce1959Choice}, giving
\begin{equation}
 \frac{p_{ij}}{p_{ii}}=K(d_{ij}).
 \label{eq:rao-resposta-correcta}
\end{equation}
Since $d_{ij}=d_{ji}$, we have $p_{ij}/p_{ii}=p_{ji}/p_{jj}$, although the confusion probabilities $p_{ij}$ and $p_{ji}$ themselves may differ. If $K$ is known, inverting it gives each distance. Even if $K$ is unknown, the same function applies to both configurations. Because $K$ is strictly decreasing, equal similarities imply equal distances. Thus, identical response matrices imply equal distances between every corresponding pair of readout representations. Conversely, equal distances give identical response matrices by Eq.~\eqref{eq:probabilitats-normalitzades}. Two configurations with the same pairwise distances differ only by an orthogonal transformation (a rotation or reflection) and a translation. This is the Euclidean congruence criterion~\cite{YoungHouseholder1938}, which gives
\begin{equation}
\begin{aligned}
 P^{(1)}=P^{(2)}
 &\quad\Longleftrightarrow\quad
 z_i^{(2)}=Qz_i^{(1)}+h\quad\text{for every }i,\\
 &\hspace{34mm}\text{for some }Q\in O(d),\ h\in\mathbb R^d.
\end{aligned}
\label{eq:invariancia-isometrica}
\end{equation}
A common orthogonal transformation followed by a translation can move every output while preserving all response probabilities. Conversely, any change in even one readout distance must alter the response matrix.

Appendix~A1 examines how this result extends to response biases and what can be inferred when the similarity function differs between configurations. We next ask whether allowing sensitivity to vary can preserve response probabilities when readout distances change.

\subsection*{Characterising the generalised Shepard law through scale compensation}

With the same similarity function in both configurations, any change in readout distances alters the response matrix. We now allow the similarity function to depend on a sensitivity parameter and ask whether adjusting this parameter can preserve all response probabilities when distances change uniformly:
\begin{equation}
 d_{ij}^{(2)}=a\,d_{ij}^{(1)},\qquad a>0.
\end{equation}
Here $a>1$ describes an expansion and $0<a<1$ a contraction.

Consider a family of similarity functions
\begin{equation}
 K(r;\lambda)=e^{-\lambda\phi(r)},\qquad r\geq0,\quad\lambda>0,
 \label{eq:nucli-separable}
\end{equation}
where $\phi$ is continuous and strictly increasing on $[0,\infty)$, with $\phi(0)=0$. Both configurations use the same function $\phi$, but their sensitivities may differ. Increasing $\lambda$ reduces similarity at every positive distance, whereas decreasing it increases similarity.

By Eq.~\eqref{eq:rao-resposta-correcta}, preserving all response probabilities requires
\[
 \lambda_2\phi\bigl(a d_{ij}^{(1)}\bigr)
 =
 \lambda_1\phi\bigl(d_{ij}^{(1)}\bigr)
 \qquad\text{for all }i,j.
\]
We seek functions $\phi$ for which a single sensitivity adjustment can compensate for any uniform change of scale at all distances. For each $a>0$, this requires the ratio $\phi(ar)/\phi(r)$ to be independent of $r>0$. This is the classical scale-invariance problem for psychophysical laws~\cite{Luce1959Psychophysical}.

\begin{proposition}[Characterisation of global scale compensation]
\label{thm:compensacio-escala}
Consider the family of similarity functions
\[
 K(r;\lambda)=e^{-\lambda\phi(r)},\qquad r\geq0,\quad\lambda>0,
\]
where $\phi$ is continuous and strictly increasing on $[0,\infty)$, with $\phi(0)=0$. The function $\phi$ has the form $\phi(r)=Cr^\rho$ for some $C,\rho>0$ if and only if, for every $a>0$ and $\lambda_1>0$, there exists a sensitivity $\lambda_2>0$ such that
\[
 e^{-\lambda_2\phi(ar)}
 =
 e^{-\lambda_1\phi(r)}
 \quad\text{for all }r\geq0.
\]
The compensating sensitivity is then unique and satisfies
\begin{equation}
 \lambda_2=\frac{\lambda_1}{a^\rho}.
 \label{eq:llei-compensacio}
\end{equation}
\end{proposition}

The requirement selects a family and leaves the exponent undetermined (Appendix~A2). Absorbing $C$ into $\lambda$ gives the generalised Shepard law
\begin{equation}
 K(r;\lambda)=e^{-\lambda r^\rho}.
 \label{eq:nucli-potencia}
\end{equation}
The case $\rho=1$ gives Shepard's exponential law~\cite{Shepard1987}, whose relation to measurement invariance was examined by Frank~\cite{Frank2018}. The case $\rho=2$ gives Gaussian similarity.

For two finite configurations with a common exponent $\rho>0$, equality of the similarities now gives
\begin{equation}
 P^{(1)}=P^{(2)}
 \quad\Longleftrightarrow\quad
 d_{ij}^{(2)}=\left(\frac{\lambda_1}{\lambda_2}\right)^{1/\rho}d_{ij}^{(1)}
 \quad\text{for all }i,j.
 \label{eq:equivalencia-probabilitats}
\end{equation}
Equivalently, for a common $Q\in O(d)$ and $h\in\mathbb R^d$,
\begin{equation}
 z_i^{(2)}=aQz_i^{(1)}+h,\qquad
 a=\left(\frac{\lambda_1}{\lambda_2}\right)^{1/\rho}.
\end{equation}
Thus a single sensitivity adjustment can absorb a uniform change of scale. It cannot correct unequal proportional changes across pairs.

This equivalence gives a behavioural interpretation of linear centred kernel alignment (CKA)~\cite{KornblithEtAl2019Drift}. Let $Z_1$ and $Z_2$ contain the readout representations of the same $N=m+1$ stimuli in corresponding rows. Define the centring matrix $H=I_N-\mathbf{1}\mathbf{1}^\top/N$, so that $HZ_\ell$ subtracts the mean representation from each row, and write $G_\ell=(HZ_\ell)(HZ_\ell)^\top$. Linear CKA is the Frobenius cosine between these centred Gram matrices,
\[
  \operatorname{CKA}_{\rm lin}(Z_1,Z_2)
  =\frac{\langle G_1,G_2\rangle_F}{\|G_1\|_F\|G_2\|_F}.
\]

\begin{corollary}[Behavioural interpretation of perfect linear CKA]
\label{cor:cka}
Let $Z_1$ and $Z_2$ each contain at least two distinct readout representations. Under the normalised Luce rule with $K(r;\lambda)=e^{-\lambda r^\rho}$ and a common exponent $\rho>0$, for any fixed $\lambda_1>0$,
\begin{equation}
\begin{aligned}
 &\operatorname{CKA}_{\rm lin}(Z_1,Z_2)=1\\
 &\quad\Longleftrightarrow\quad
 \exists!\,\lambda_2>0\ \text{such that}\
 P(Z_2,\lambda_2)=P(Z_1,\lambda_1),
\end{aligned}
\label{eq:cka-choice}
\end{equation}
where $P(Z,\lambda)$ denotes the full response matrix.
\end{corollary}

\begin{proof}
Equality in the Cauchy--Schwarz inequality with positive inner product gives $G_2=a^2G_1$ for some $a>0$ exactly when linear CKA equals one. By double centring squared distances, this is equivalent to $d_{ij}^{(2)}=a d_{ij}^{(1)}$ for all pairs. Equation~\eqref{eq:equivalencia-probabilitats} now gives both directions, with $\lambda_2=\lambda_1/a^\rho$. At least one distance is positive, so the scale factor and hence the compensating sensitivity are unique.
\end{proof}

Perfect linear CKA does not by itself imply identical response probabilities, because it ignores uniform changes of scale that affect choices at fixed sensitivity. Under the generalised Shepard law with a shared exponent $\rho$, the corollary gives a precise behavioural interpretation: CKA equals one if and only if a single sensitivity adjustment restores the entire response matrix. The required adjustment is determined by the scale factor
\[
 a=\frac{\|HZ_2\|_F}{\|HZ_1\|_F},
 \qquad
 \lambda_2=\frac{\lambda_1}{a^\rho}.
\]
For example, doubling all readout distances leaves CKA at one but changes response probabilities if sensitivity is held fixed. When $\rho=1$, halving sensitivity restores every original probability. Thus, the geometry determines the sensitivity required for behavioural equivalence, but does not establish that the second system actually uses it. A CKA value merely close to one provides no such exact guarantee, and by itself does not ensure similar response probabilities at fixed sensitivity.

\subsection*{Representational drift and behavioural dynamics}

So far, we have compared two configurations and established when they produce identical response probabilities. We now examine how these probabilities evolve as readout representations change over time, allowing sensitivity to change as well. We seek to determine which responses become more likely, which become less likely, and under what conditions all probabilities remain unchanged.

Under the generalised Shepard law with a fixed exponent $\rho>0$, let the readout representations and sensitivity vary over time. Define the dissimilarity potential
\begin{equation}
 V_{ij}(t)=-\log K\bigl(d_{ij}(t);\lambda(t)\bigr)
          =\lambda(t)d_{ij}(t)^\rho.
\end{equation}
This quantity combines readout distance and sensitivity: larger values correspond to lower similarity. Since $d_{ii}(t)=0$, we have $V_{ii}(t)=0$. The normalised Luce rule then becomes
\begin{equation}
 p_{ij}(t)=
 \frac{e^{-V_{ij}(t)}}{\displaystyle\sum_{k=0}^{m}e^{-V_{ik}(t)}}.
\end{equation}
If the dissimilarity potentials are differentiable in time, differentiating the response probabilities gives (Appendix~A3)
\begin{equation}
 \frac{\dot p_{ij}}{p_{ij}}=\sum_{k=0}^{m}p_{ik}\dot V_{ik}-\dot V_{ij}.
 \label{eq:dinamica-probabilitats}
\end{equation}
A dot denotes a time derivative. A response gains probability exactly when the rate of change of its potential falls below the probability-weighted mean rate for that row. A response can therefore lose probability even while its potential decreases, if the weighted mean rate is more negative.

Assume that sensitivity and all off-diagonal distances are positive and differentiable. Define
\begin{equation}
 \varepsilon_{ij}=\frac{\dot d_{ij}}{d_{ij}},\qquad i\ne j.
\end{equation}
The potential then changes at the rate
\begin{equation}
 \dot V_{ij}=V_{ij}\left(\frac{\dot\lambda}{\lambda}+\rho\,\varepsilon_{ij}\right),
 \qquad i\ne j.
 \label{eq:variacio-potencial}
\end{equation}
Equation~\eqref{eq:variacio-potencial} separates a global change in sensitivity from changes in individual readout distances. The sensitivity term is the same for every pair, whereas the relative rates of distance change may differ. A single sensitivity adjustment can therefore cancel a common relative change across all distances, but cannot cancel unequal relative changes simultaneously. Because preserving the full response matrix requires every dissimilarity potential to remain stationary, such non-uniform changes necessarily alter at least some response probabilities, regardless of how sensitivity is adjusted. The following proposition formalises this distinction.

\begin{proposition}[Instantaneous behavioural invariance]
\label{prop:invariancia-instantania}
Under the generalised Shepard law with fixed $\rho>0$, suppose sensitivity and all off-diagonal readout distances are positive and differentiable. At any given time,
\begin{equation}
 \dot p_{ij}=0\quad\forall i,j
 \quad\Longleftrightarrow\quad
 \varepsilon_{ij}=-\frac{1}{\rho}\frac{\dot\lambda}{\lambda}
 \quad\forall i\ne j.
 \label{eq:invariancia-diferencial}
\end{equation}
\end{proposition}

Since $\dot V_{ii}=0$, stationarity of $p_{ii}$ forces the weighted mean in Eq.~\eqref{eq:dinamica-probabilitats} to vanish. Stationarity of the entire row then requires every $\dot V_{ij}$ to vanish, which is also sufficient. Equation~\eqref{eq:variacio-potencial} gives the stated condition.

At fixed sensitivity, the condition reduces to $\dot d_{ij}=0$ for every pair: behavioural invariance to first order requires all readout distances to be stationary. This is the infinitesimal counterpart of the distance-preservation criterion established above. The representations themselves may still move, as in a common translation or rotation.

If the condition holds throughout an interval containing $t_0$, integration recovers the scale adjustment of Proposition~\ref{thm:compensacio-escala} for some $a(t)>0$ with $a(t_0)=1$,
\begin{equation}
 d_{ij}(t)=a(t)d_{ij}(t_0),\qquad
 \lambda(t)=\frac{\lambda(t_0)}{a(t)^\rho}.
\end{equation}
At a single instant, stationarity eliminates only the linear term in
\begin{equation}
 p_{ij}(t+\Delta t)=p_{ij}(t)+\dot p_{ij}(t)\Delta t+o(\Delta t).
\end{equation}
Equation~\eqref{eq:dinamica-probabilitats} gives the exact derivative. For a finite step, $\dot p_{ij}(t)\Delta t$ gives a local approximation, not an exact finite-step change.

\subsection*{Neural transformations and behavioural invariance under a fixed readout}

The preceding results describe behavioural invariance in terms of readout distances. We now ask which changes in neural activity preserve these distances when the readout weights remain fixed. Throughout this subsection, the similarity function is also held fixed. We focus on rotations, which preserve all neural distances, to determine when this geometric preservation also implies behavioural invariance under a fixed readout.

For a linear readout $z_i=W^\top x_i$, write $v_{ij}=x_i-x_j$. Each squared readout distance is
\begin{equation}
 d_{ij}^2=\|W^\top v_{ij}\|_2^2=v_{ij}^\top Gv_{ij},
 \qquad G=WW^\top.
 \label{eq:geometria-lector}
\end{equation}
The matrix $G$ determines how strongly differences along each neural direction contribute to readout distance. A change satisfying $W^\top\Delta x_i=0$ for every stimulus leaves all readout representations unchanged. Behavioural invariance also permits changes in these representations, provided that their pairwise distances are preserved.

Preserving distances in neural space, however, need not preserve distances in readout space. Consider a common orthogonal transformation $x_i'=Rx_i$. Although every neural distance remains unchanged, the squared readout distances become
\begin{equation}
 (d_{ij}')^2=v_{ij}^\top R^\top GRv_{ij}.
\end{equation}
For the given stimulus configuration, behavioural invariance is therefore equivalent to
\begin{equation}
 v_{ij}^\top(R^\top GR-G)v_{ij}=0
 \qquad\text{for every pair }i,j.
 \label{eq:finite-rotation}
\end{equation}
This condition concerns only the differences between the activity patterns in that configuration. Requiring the transformation to preserve behaviour for every possible configuration gives the stronger condition
\[
 R^\top GR=G.
\]

For a continuous rotation $R(\theta)=e^{\theta A}$, where $A^\top=-A$ is its generator, preservation for every configuration throughout the rotation is equivalent to
\begin{equation}
 R(\theta)^\top G R(\theta)=G\quad\forall\theta
 \quad\Longleftrightarrow\quad [G,A]=GA-AG=0.
 \label{eq:compatibilitat-rotacio}
\end{equation}
Appendix~A4 provides the derivation. Thus, rotations within an eigenspace of $G$ preserve all readout distances: they mix neural directions to which the readout assigns the same weight. This includes rotations within the null space, whose directions do not contribute to the output. A continuous rotation that mixes eigenspaces with different eigenvalues cannot preserve readout distances for every configuration throughout its path.

\subsection*{Exact recovery after a finite change in neural activity}

We now allow the readout weights to change and ask whether a new linear readout can recover the original response probabilities after a finite change in neural activity. Let $x_i^{(1)}\in\mathbb R^{n_1}$ and $x_i^{(2)}\in\mathbb R^{n_2}$ denote the activity patterns associated with the same stimulus $i$ in the two configurations, and let $z_i^{(1)}=W_1^\top x_i^{(1)}$. The stimuli and response alternatives are the same in both configurations, but no correspondence between individual neurons is required, and the population sizes may differ. Here, recovery means that suitable new weights exist; it does not require that they can be reached through a gradual adjustment of the original readout.

\begin{proposition}[Exact recovery by an adaptive readout]
\label{prop:finite-recovery}
Under the normalised Luce rule with the same strictly decreasing similarity function in both configurations, there exists an unrestricted linear readout $W_2\in\mathbb R^{n_2\times d}$ that reproduces the full response matrix of the first configuration if and only if there exist $L\in\mathbb R^{d\times n_2}$ and $b\in\mathbb R^d$ such that
\begin{equation}
 z_i^{(1)}=Lx_i^{(2)}+b
 \qquad\text{for every }i.
 \label{eq:finite-recovery}
\end{equation}
\end{proposition}

\begin{proof}
By Eq.~\eqref{eq:invariancia-isometrica}, exact recovery implies
$W_2^\top x_i^{(2)}=Qz_i^{(1)}+c$ for a common orthogonal matrix
$Q$ and translation $c$. Multiplication by $Q^\top$ gives
Eq.~\eqref{eq:finite-recovery}, with $L=Q^\top W_2^\top$ and
$b=-Q^\top c$. Conversely, choosing $W_2=L^\top$ gives
$W_2^\top x_i^{(2)}=z_i^{(1)}-b$, preserving every pairwise
distance and hence every response probability.
\end{proof}

The later activity patterns must therefore allow a single linear map to reconstruct all differences between the original readout representations. The translation $b$ does not affect these differences and need not be implemented by the readout.

To see what can prevent recovery, consider any affine dependency among the later activity patterns, given by coefficients $\alpha_i$, not all zero, satisfying
\[
 \sum_{i=0}^{m}\alpha_i=0,\qquad
 \sum_{i=0}^{m}\alpha_i x_i^{(2)}=0.
\]
Equation~\eqref{eq:finite-recovery} requires the same coefficients to satisfy
\[
 \sum_{i=0}^{m}\alpha_i z_i^{(1)}=0.
\]
Conversely, this condition for every affine dependency suffices for recovery (Appendix~A5). For example, if one later activity pattern is the midpoint of two others, its original readout representation must also have been the midpoint of the corresponding representations. A violation rules out exact recovery even if all three stimuli remain distinguishable.

A loss of neural dimensions therefore need not prevent recovery, provided that the later activity patterns can still express all the original readout differences. If the later activity patterns are affinely independent, an unrestricted linear readout can reproduce any target configuration in $\mathbb R^d$ up to a common translation. For $N$ stimuli, this independence means that the centred activity matrix has rank $N-1$. Exact behavioural recovery is then possible even if the neural distances have changed.

\subsection*{First-order compensation as neural activity drifts}

The existence of a readout that recovers behaviour after a finite change does not establish whether the original readout can preserve behaviour as drift begins. We now fix the initial weights and consider a differentiable trajectory of neural activity in a common neural coordinate system. We ask whether a simultaneous adjustment of the weights can keep every response probability stationary at the initial time.

All quantities and time derivatives below are evaluated at the initial time unless otherwise stated. Differentiating $z_i=W^\top x_i$ gives
\begin{equation}
 \dot z_i=W^\top\dot x_i+\dot W^\top x_i.
 \label{eq:variacio-representacio-lector}
\end{equation}
The first term is the effect of neural drift through the original readout. The second is the effect of changing the weights. The same weight velocity $\dot W$ acts on every stimulus.

We call an adjustment \emph{compensating to first order} if $\dot p_{ij}=0$ for every $i,j$. Under the generalised Shepard law with fixed sensitivity and exponent, Proposition~\ref{prop:invariancia-instantania} makes this equivalent, for pairwise distinct readout representations, to
\begin{equation}
 \dot d_{ij}
 =
 \frac{(z_i-z_j)^\top(\dot z_i-\dot z_j)}{d_{ij}}
 =0
 \qquad (i\ne j).
 \label{eq:variacio-distancia-lector}
\end{equation}
Only the component of the relative velocity along the line joining two representations changes their distance to first order.

Differentiating Eq.~\eqref{eq:geometria-lector} separates the contributions of neural drift and readout adaptation. With $\dot v_{ij}=\dot x_i-\dot x_j$ and $\dot G=\dot W\,W^\top+W\,\dot W^\top$,
\begin{equation}
 \frac{\dot d_{ij}}{d_{ij}}
 =
 \frac{\overbrace{v_{ij}^\top G\,\dot v_{ij}}^{\text{neural drift}}
       +\overbrace{\tfrac12 v_{ij}^\top\dot G\,v_{ij}}^{\text{readout adaptation}}}
      {v_{ij}^\top Gv_{ij}},
 \qquad i\ne j.
 \label{eq:deformacio-lector-adaptable}
\end{equation}
At fixed sensitivity, these contributions must cancel for every pair. The question is whether one weight velocity $\dot W$ can produce all the required cancellations simultaneously.

\begin{proposition}[First-order compensation by an adaptive readout]
\label{prop:compensacio-lector}
Consider the normalised Luce rule with $K(r;\lambda)=e^{-\lambda r^\rho}$ and fixed $\lambda,\rho>0$. Suppose the readout representations $z_i=W^\top x_i$ are pairwise distinct and affinely span $\mathbb R^d$. For a given neural drift $\{\dot x_i\}$, there exists an unrestricted weight velocity $\dot W$ that preserves the full response matrix to first order if and only if there exist $L\in\mathbb R^{d\times n}$ and $b\in\mathbb R^d$ such that
\begin{equation}
 W^\top\dot x_i=Lx_i+b
 \qquad\text{for every }i.
 \label{eq:criteri-compensacio-afi}
\end{equation}
\end{proposition}

\begin{proof}
Choosing $\dot W=-L^\top$ leaves the common translation velocity $\dot z_i=b$. Conversely, under the affine-span assumption, any velocity preserving all pairwise distances to first order is an infinitesimal rigid motion~\cite{GraverServatiusServatius1993}. Thus $\dot z_i=\Omega z_i+b$ with $\Omega^\top=-\Omega$. Equation~\eqref{eq:variacio-representacio-lector} gives
\[
 W^\top\dot x_i=(\Omega W^\top-\dot W^\top)x_i+b,
\]
as required.
\end{proof}

Propositions~\ref{prop:finite-recovery} and~\ref{prop:compensacio-lector} impose affine conditions on different quantities. Exact recovery requires the later activity patterns to reproduce the original readout representations up to translation. First-order compensation requires the drift projected through the original readout, $W^\top\dot x_i$, to be an affine function of the initial activity patterns. This condition concerns the projected drift, not the full neural drift.

Equivalently, every affine dependency among the initial activity patterns must also hold among the projected drift vectors. Under the assumptions of Proposition~\ref{prop:compensacio-lector}, violating this condition makes first-order compensation impossible, even when all weights can change freely. Appendix~A5 extends the criterion to readout representations that span a lower-dimensional affine space and considers variable sensitivity.

Exact recovery after a finite change and first-order compensation from the original weights are distinct properties: neither guarantees the other. A readout may recover the original probabilities after drift without admitting a compensating weight velocity at its onset. Conversely, cancelling every initial probability derivative does not guarantee exact recovery at later times. Appendix~A6 gives analytic counterexamples and conditions under which recovery can be achieved along a differentiable path of weights.

\section*{Discussion}

In recent years, the alignment of internal representations across different systems and modalities, or within the same system over time, has become a highly active field of research~\cite{Sucholutsky2025,MicouOLeary2026}. In their position paper on alignment, Sucholutsky et al.~\cite{Sucholutsky2025} outline open problems in the field. One of these concerns the conditions under which alignment between the representations of two systems translates into alignment of their behaviour. One of the main results presented in this paper is the formal relationship between the geometry of readout space and the preservation of all response probabilities. On the basis of this mathematical relationship, we lay the foundations for a behavioural interpretation of measures of representational alignment. These results also apply to representational drift and allow us to establish when such changes preserve behaviour and when readout adaptation can compensate for them.

Our results concern identification tasks involving a collection of stimuli, with behaviour described by the complete normalised confusion matrix. This is important because two systems can achieve the same accuracy yet confuse different stimuli~\cite{geirhos2020neurips-beyond}. In this framework, we show that two systems sharing the same strictly decreasing similarity function exhibit the same behaviour if and only if the distances between the readout representations of the stimuli are preserved (Eq.~\eqref{eq:invariancia-isometrica}). Clearly, the coordinates of the stimulus representations in readout space can vary. It is important to distinguish neural activity from its projection into readout space. The readout weights determine how different neural directions contribute to readout distances (Eq.~\eqref{eq:geometria-lector})~\cite{KaufmanEtAl2014}. Thus, a common rotation of neural activity patterns always preserves neural geometry, but the preservation of behaviour also depends on how the readout operates or adapts.

Two readout configurations generated by the same set of stimuli can have the same shape but differ by a global scale factor. This change alters response probabilities if sensitivity is held fixed. In Proposition~\ref{thm:compensacio-escala}, we show that, within the family of similarity functions considered, the generalised Shepard law is the only one that allows any uniform change of scale to be compensated at all distances by a single sensitivity adjustment. This result gives the law a functional interpretation in the context of alignment: the shared shape of the configurations permits behavioural equivalence, while the difference in scale determines the required sensitivity adjustment.

As Sucholutsky et al.~\cite{Sucholutsky2025} point out, representational alignment alone does not guarantee equivalent behaviour. In Corollary~\ref{cor:cka}, we show that, under generalised Shepard similarity, a linear CKA value of one between readout configurations is equivalent to the existence of a unique sensitivity adjustment that makes all response probabilities equal. This result provides a precise behavioural interpretation of perfect alignment as measured by CKA.

Our results connect with the Platonic representation hypothesis~\cite{pmlr-v235-huh24a} from a functional perspective: within our model, shared geometry is a necessary consequence of behavioural equivalence on a task. This perspective complements the evidence provided by Cheng et al.~\cite{ChengEtAl2026PlatosKey}, who show that centring, orthogonal alignment and uniform scaling enable representations to be transferred between language models to answer general knowledge questions.

The results discussed so far also apply when the configurations being compared come from the same system at different times. This is the setting of representational drift studied in neuroscience~\cite{ZivEtAl2013,Driscoll}. Eppler et al.~\cite{EpplerEtAl2026RandomNetworks} show that similarities between activity patterns can remain stable during drift through the properties of networks with random connectivity. Our framework complements this approach by specifying which geometric relations must be preserved in readout space for all response probabilities to remain unchanged, even when neural activity changes substantially. The framework also describes behavioural dynamics: it determines which responses gain or lose probability as readout distances and sensitivity change (Eq.~\eqref{eq:dinamica-probabilitats}). It further characterises when readout adaptation can recover the original response probabilities or preserve them to first order (Propositions~\ref{prop:finite-recovery} and~\ref{prop:compensacio-lector}).

Readout adaptation has been proposed as a mechanism for maintaining a stable readout of changing representations through Hebbian and homeostatic plasticity~\cite{RuleOLeary2022}. Our framework complements these approaches by establishing when a suitable adjustment exists, without specifying a learning rule. Exact recovery of response probabilities requires the later neural activity patterns to support the reconstruction, through a single linear transformation, of all differences between the original readout representations (Proposition~\ref{prop:finite-recovery}). Successful recovery does not, however, imply that neural geometry has been preserved. If the later activity patterns are affinely independent, an unrestricted linear readout can reproduce any target configuration in readout space up to a common translation. In this case, successful recovery reflects the flexibility of the readout and places no constraint on how neural distances have changed.

First-order compensation imposes a different condition because it starts from the original weights and considers how they can be adjusted as drift begins. Under the assumptions of Proposition~\ref{prop:compensacio-lector}, such compensation is possible if and only if the affine dependencies among the initial neural activity patterns also hold among the drift vectors projected through the readout. The constraint arises because a single weight adjustment must act on all stimuli simultaneously. Consequently, some changes cannot be compensated to first order by any adaptation of the linear readout, even when all weights are unrestricted. These criteria distinguish structural limits on recovery and compensation from the difficulties a learning mechanism may encounter in finding suitable weights.

The exact criteria established in this work provide a theoretical reference for studying behavioural stability in real systems, where invariance conditions may hold only approximately. A natural extension would be to quantify how departures from these conditions translate into changes in response probabilities, taking sensitivity into account. Generalisation beyond the stimuli examined raises a further question: an adjustment that preserves behaviour on a finite set may fail for additional stimuli, which can introduce further relations that the same readout must respect. Extending the criteria to continuous families of stimuli would address this question and connect the framework with the hypothesis that neural activity is organised on low-dimensional manifolds~\cite{GallegoEtAl2017}. Such an extension would allow us to examine how deformations of these manifolds affect readout geometry and how much deformation can occur without substantially altering behaviour. This perspective could also inform brain--computer interfaces (BCIs), where aligning neural manifolds has already been used to maintain stable control despite changes in neural recordings~\cite{DegenhartEtAl2020}. In particular, our criteria could help determine when readout recalibration can preserve selection probabilities in tasks with a discrete set of alternatives despite changes in neural activity.

\section*{Acknowledgements}
The author wishes to thank Héctor Balsells, Kiko Belchí, Gabriel Mattioli, Arnau Metaute, and Eduard Roure for their interest and helpful comments. This research was supported by funding from the Department of Research and Universities of the Generalitat de Catalunya and Universitat Ramon Llull.

\begingroup
\small
\setlength{\bibsep}{3pt}
\bibliographystyle{unsrtnat}
\bibliography{references}
\endgroup

\newpage

\section*{Supporting Information Appendix}

\subsection*{A1. Behavioural invariance and Euclidean isometry}
\label{Appendix_A1}
Let $\{z_i^{(1)}\}_{i=0}^{m}$ and $\{z_i^{(2)}\}_{i=0}^{m}$ be two
labelled configurations in $\mathbb R^d$ representing the same
stimuli. Suppose that both use the same positive, strictly
decreasing similarity function $K$ on $[0,\infty)$, normalised
by $K(0)=1$.

Under the choice rule \eqref{eq:probabilitats-normalitzades},
the probability-ratio identity \cite{Luce1959Choice} gives
\[
\frac{p_{ij}^{(\ell)}}{p_{ii}^{(\ell)}}
=
K\!\left(d_{ij}^{(\ell)}\right),
\qquad \ell\in\{1,2\}.
\]
The denominators are positive because $K(0)=1$ and each
normalising sum is positive. Equality of the response matrices
therefore implies equality of all corresponding similarities
and, by injectivity of $K$, equality of all corresponding
pairwise distances. Conversely, equal pairwise distances give
identical similarities, normalising sums, and response
probabilities.

By the classical Euclidean congruence criterion
\cite{YoungHouseholder1938}, two labelled configurations in
$\mathbb R^d$ have identical pairwise distances if and only if
there exist $Q\in O(d)$ and $h\in\mathbb R^d$ such that
\[
z_i^{(2)}=Qz_i^{(1)}+h
\qquad\text{for every }i.
\]
This proves \eqref{eq:invariancia-isometrica}. The correspondence
uniquely determines the isometry between the affine spans of the
two configurations. If their affine dimension is less than $d$,
the extension to the ambient space is not unique. The criterion
also applies to configurations containing coincident points.

\paragraph{Configuration-specific similarity functions.}
Suppose instead that each configuration uses its own positive,
strictly decreasing function $K_\ell$, with $K_\ell(0)=1$.
The probability-ratio identity gives
\[
p_{ij}^{(1)}=p_{ij}^{(2)}
\quad\text{for all }i,j
\quad\Longleftrightarrow\quad
K_1\!\left(d_{ij}^{(1)}\right)
=
K_2\!\left(d_{ij}^{(2)}\right)
\quad\text{for all }i,j.
\]
Consequently, equality of the response matrices implies that,
for any two stimulus pairs $(i,j)$ and $(k,l)$,
\[
d_{ij}^{(1)}<d_{kl}^{(1)}
\quad\Longleftrightarrow\quad
d_{ij}^{(2)}<d_{kl}^{(2)},
\]
and likewise for equality. Since strict decrease and
$K_\ell(0)=1$ imply $K_\ell(r)=1$ exactly when $r=0$,
the configurations must also have the same coincident pairs.

Conversely, suppose that the two finite configurations have
the same ordering of pairwise distances, including ties, and
the same coincident pairs. Fix any positive, strictly decreasing
function $K_1$ with $K_1(0)=1$. We construct a function $K_2$
that produces the same response matrix. 

If all points in each configuration coincide, take
$K_2(r)=e^{-r}$. Otherwise, list the distinct positive
distances in the second configuration as
$0<s_1<\cdots<s_q$. The shared ordering and ties associate
each $s_k$ with a unique distance $r_k$ in the first configuration,
where $0<r_1<\cdots<r_q$. Set
\[
K_2(0)=1,
\qquad
K_2(s_k)=K_1(r_k)
\quad (k=1,\ldots,q).
\]
These assigned values are positive and strictly decreasing.
Linear interpolation between successive assigned points defines
a continuous, positive, strictly decreasing function on $[0,s_q]$.
For $r>s_q$, extend it by
\[
K_2(r)=K_1(r_q)e^{-(r-s_q)}.
\]

By construction,
$K_2(d_{ij}^{(2)})=K_1(d_{ij}^{(1)})$ for every pair, so the
normalised response matrices agree. Thus matching distance
orderings and coincident pairs guarantee the existence of a
suitable second similarity function. For two functions fixed
in advance, equality of the response matrices still requires
equality of their values at every corresponding pairwise distance.

\paragraph{Multiplicative response biases.}
Return to a shared positive, strictly decreasing function $K$,
with $K(0)=1$, and allow positive response weights
$b_j^{(\ell)}$ that depend on the response alternative but not
on the presented stimulus:
\[
p_{ij}^{(\ell)}
=
\frac{b_j^{(\ell)}K(d_{ij}^{(\ell)})}
{\displaystyle\sum_{k=0}^{m}
 b_k^{(\ell)}K(d_{ik}^{(\ell)})},
\qquad \ell\in\{1,2\}.
\]
The probability ratios now satisfy
\[
\frac{p_{ij}^{(\ell)}}{p_{ii}^{(\ell)}}
=
\frac{b_j^{(\ell)}}{b_i^{(\ell)}}
K(d_{ij}^{(\ell)}).
\]
By symmetry of the distances, the bias factors cancel in
Shepard's symmetrised measure \cite{Shepard1987}:
\[
\sqrt{
\frac{p_{ij}^{(\ell)}p_{ji}^{(\ell)}}
     {p_{ii}^{(\ell)}p_{jj}^{(\ell)}}
}
=
K(d_{ij}^{(\ell)}).
\]
Thus, equality of the response matrices still implies equality
of all corresponding similarities and, by injectivity of $K$,
of all corresponding distances. Substituting these equalities
into the probability-ratio identity then gives
\[
\frac{b_j^{(1)}}{b_i^{(1)}}
=
\frac{b_j^{(2)}}{b_i^{(2)}}
\qquad\text{for all }i,j.
\]
Equivalently, there exists a constant $c>0$ such that
$b_j^{(2)}=c\,b_j^{(1)}$ for every $j$. Conversely, equal
pairwise distances and proportional response weights give
identical response probabilities, since the common factor
$c$ cancels in the normalisation. Hence
\[
\begin{aligned}
&p_{ij}^{(1)}=p_{ij}^{(2)}
\quad\text{for all }i,j
\\
&\quad\Longleftrightarrow\quad
\begin{cases}
d_{ij}^{(1)}=d_{ij}^{(2)}
&\text{for all }i,j,\\
b_j^{(2)}=c\,b_j^{(1)}
&\text{for all }j,\ \text{for some }c>0.
\end{cases}
\end{aligned}
\]
In particular, when relative response biases are fixed across
configurations, behavioural invariance is again equivalent to
a common Euclidean isometry. When relative biases vary,
preserving the geometry alone is insufficient to preserve
the response matrix. These conclusions apply to the
multiplicative, stimulus-independent bias model specified
above.

\subsection*{A2. Characterising the generalised Shepard law through scale compensation}

\begin{proof}[Proof of Proposition~\ref{thm:compensacio-escala}]
The necessity argument uses the classical characterisation of
power laws through scale invariance \cite{Luce1959Psychophysical}.

\emph{Necessity.}
Suppose that for every $a>0$ and $\lambda_1>0$ there exists
$\lambda_2>0$, independent of $r$, such that
$K(ar;\lambda_2)=K(r;\lambda_1)$ for all $r\geq0$.
Taking logarithms gives
\[
 \lambda_2\phi(ar)=\lambda_1\phi(r).
\]
Since $\phi$ is strictly increasing and $\phi(0)=0$, we have
$\phi(1)>0$. Evaluating at $r=1$ gives
$\lambda_1/\lambda_2=\phi(a)/\phi(1)$. The same adjustment applies
at every distance, so
\[
 \phi(ar)=\frac{\phi(a)\phi(r)}{\phi(1)}
 \qquad (a,r>0).
\]
Thus $f(r)=\phi(r)/\phi(1)$ is positive, continuous, and
multiplicative on $(0,\infty)$. The continuous function
$g(u)=\log f(e^u)$ therefore satisfies Cauchy's equation
\[
 g(u+v)=g(u)+g(v)
 \qquad (u,v\in\mathbb R).
\]
Writing $\rho=g(1)$, additivity gives $g(q)=\rho q$ for every
rational $q$, and continuity extends this identity to all real
arguments. Consequently,
$\phi(r)=Cr^\rho$ for $r>0$, with $C=\phi(1)>0$.
Strict increase gives $\rho>0$, and $\phi(0)=0$ extends the
formula to $r=0$.

\emph{Sufficiency.}
Suppose $\phi(r)=Cr^\rho$ with $C,\rho>0$. For any $a>0$ and
$\lambda_1>0$, choosing $\lambda_2=\lambda_1/a^\rho$ gives
\[
 \lambda_2\phi(ar)=\lambda_2a^\rho\phi(r)=\lambda_1\phi(r)
 \qquad (r\geq0).
\]
Thus $K(ar;\lambda_2)=K(r;\lambda_1)$ at every distance.
The adjustment is unique, since equality at $r=1$ already
determines $\lambda_2$.
\end{proof}

\paragraph{Geometric consequence.}
After absorbing $C$ into $\lambda$, consider two finite
configurations in $\mathbb R^d$ with sensitivities
$\lambda_1,\lambda_2>0$ and a common exponent $\rho>0$.
For the family $K(r;\lambda)=\exp(-\lambda r^\rho)$,
the probability-ratio identity \eqref{eq:rao-resposta-correcta}
and the normalised Luce rule give
\[
\begin{aligned}
 p_{ij}^{(1)}=p_{ij}^{(2)}\quad\forall i,j
 &\quad\Longleftrightarrow\quad
 \lambda_1(d_{ij}^{(1)})^\rho
 =\lambda_2(d_{ij}^{(2)})^\rho\quad\forall i,j \\
 &\quad\Longleftrightarrow\quad
 d_{ij}^{(2)}=a\,d_{ij}^{(1)}\quad\forall i,j,
\end{aligned}
\]
where
\[
 a=\left(\frac{\lambda_1}{\lambda_2}\right)^{1/\rho}>0.
\]
The second equivalence uses the injectivity of
$r\mapsto r^\rho$ on $[0,\infty)$.

The last condition states that $\{z_i^{(1)}\}$ and
$\{z_i^{(2)}/a\}$ have identical pairwise distances.
By the Euclidean congruence criterion in Appendix~A1, the
response matrices therefore agree if and only if there exist
$Q\in O(d)$ and $h\in\mathbb R^d$ such that
\[
 z_i^{(2)}=aQz_i^{(1)}+h
 \qquad\text{for every }i.
\]

\subsection*{A3. Drift and the dynamics of choice}

\paragraph{Choice dynamics.}
Let the potentials $V_{ij}(t)$ be differentiable and write
$Z_i=\sum_{k=0}^{m}e^{-V_{ik}}$. Since $p_{ij}=e^{-V_{ij}}/Z_i$,
logarithmic differentiation gives
\[
\frac{\dot p_{ij}}{p_{ij}}
=-\dot V_{ij}-\frac{\dot Z_i}{Z_i}
=\sum_{k=0}^{m}p_{ik}\dot V_{ik}-\dot V_{ij}.
\]
This proves \eqref{eq:dinamica-probabilitats}.

\paragraph{Instantaneous invariance.}
At a given time, all probabilities in row $i$ are stationary if and
only if the rates $\dot V_{ij}$ are equal across that row. Their
common value must then be zero, since $V_{ii}(t)=0$ identically.

Now let $V_{ij}=\lambda d_{ij}^{\rho}$ with fixed $\rho>0$.
Assume that $\lambda$ and the off-diagonal distances are positive
and differentiable. Writing $\varepsilon_{ij}=\dot d_{ij}/d_{ij}$
for $i\ne j$, we have
\[
\dot V_{ij}
=V_{ij}\left(\frac{\dot\lambda}{\lambda}
             +\rho\,\varepsilon_{ij}\right).
\]
Hence the full response matrix is stationary if and only if
\[
\varepsilon_{ij}=-\frac{1}{\rho}\frac{\dot\lambda}{\lambda}
\qquad\text{for every }i\ne j,
\]
which gives \eqref{eq:invariancia-diferencial}.

When all off-diagonal distances have a common relative rate of change
$\varepsilon$, the choice dynamics factorise:
\[
\frac{\dot p_{ij}}{p_{ij}}
=\left(\frac{\dot\lambda}{\lambda}+\rho\,\varepsilon\right)
  (\bar V_i-V_{ij}),
\qquad
\bar V_i=\sum_{k=0}^{m}p_{ik}V_{ik}.
\]
If the first factor is positive, responses with potentials below
the row mean become more likely and those above it become less
likely. A negative factor reverses these changes.

\paragraph{Invariance over an interval.}
If \eqref{eq:invariancia-diferencial} holds throughout an interval
containing $t_0$, then $\lambda(t)d_{ij}(t)^\rho$ is constant
for each pair. Equivalently,
\[
d_{ij}(t)=a(t)d_{ij}(t_0),
\qquad
a(t)=\left(\frac{\lambda(t_0)}{\lambda(t)}\right)^{1/\rho}.
\]
Conversely, this common rescaling preserves every potential and hence
the full response matrix throughout the interval. Stationarity at
$t_0$ alone gives only
$p_{ij}(t_0+\Delta t)=p_{ij}(t_0)+o(\Delta t)$.

\subsection*{A4. Orthogonal transformations under a fixed readout}

Let $z_i=W^\top x_i$, $G=WW^\top$, and $v_{ij}=x_i-x_j$.
Under an orthogonal transformation $x_i'=Rx_i$, the change in
squared readout distance is
\[
(d_{ij}')^2-d_{ij}^2
=v_{ij}^\top(R^\top G R-G)v_{ij}.
\]
For a given stimulus configuration, all readout distances are
preserved if and only if this expression vanishes for every pair.
Preservation for every configuration requires the quadratic form
to vanish on all of $\mathbb R^n$. Since $R^\top G R-G$ is
symmetric, this is equivalent to $R^\top G R=G$.

Now let $R(\theta)=e^{\theta A}$ with $A^\top=-A$. Differentiating
the transformed quadratic form gives
\[
\frac{d}{d\theta}\bigl(R(\theta)^\top G R(\theta)\bigr)
=R(\theta)^\top [G,A]R(\theta),
\qquad [G,A]=GA-AG.
\]
If $R(\theta)^\top G R(\theta)=G$ for every $\theta$, evaluating
the derivative at $\theta=0$ gives $[G,A]=0$. Conversely, if
$[G,A]=0$, the derivative vanishes for every $\theta$. Since
$R(0)=I_n$, the transformed metric equals $G$ throughout.
This proves Eq.~\eqref{eq:compatibilitat-rotacio}.

In an orthonormal eigenbasis of $G$, with eigenvalues $\gamma_k$,
the commutator has entries $[G,A]_{k\ell}=(\gamma_k-\gamma_\ell)A_{k\ell}$.
Thus a rotation preserves readout distances for every configuration
and all angles precisely when its generator preserves each eigenspace
of $G$, including the null space. Directions with the same metric
weight may rotate into one another without affecting behaviour.

\subsection*{A5. Exact recovery and first-order compensation}

Let the activity patterns $x_i$, the readout weights $W$, and the
sensitivity $\lambda>0$ vary differentiably with time.
All quantities and time derivatives below are evaluated at the
reference time unless otherwise stated. Assume $d_{ij}>0$ for
$i\ne j$. With $v_{ij}=x_i-x_j$ and $G=WW^\top$, we have
\[
 \dot v_{ij}=\dot x_i-\dot x_j,
 \qquad
 \dot G=\dot W\,W^\top+W\,\dot W^\top.
\]
Differentiating $d_{ij}^2=v_{ij}^\top Gv_{ij}$ and using the
symmetry of $G$ gives
\[
 2d_{ij}\dot d_{ij}
 =
 2v_{ij}^\top G\,\dot v_{ij}
 +v_{ij}^\top\dot G\,v_{ij}.
\]
Dividing by $2d_{ij}^2$ yields
Eq.~\eqref{eq:deformacio-lector-adaptable}.

For $V_{ij}=\lambda d_{ij}^{\rho}$ with fixed $\rho>0$, the
instantaneous invariance criterion of Appendix~A3 applies.
Thus $\dot p_{ij}=0$ for all $i,j$ if and only if
\begin{equation}
 \frac{v_{ij}^\top G\,\dot v_{ij}
       +\tfrac12 v_{ij}^\top\dot G\,v_{ij}}
      {v_{ij}^\top Gv_{ij}}
 =
 -\frac{1}{\rho}\frac{\dot\lambda}{\lambda}
 \qquad\text{for every }i\ne j.
 \label{eq:compensacio-lector}
\end{equation}

\paragraph{Proof of Proposition~\ref{prop:compensacio-lector} for arbitrary affine dimension.}
Retain all assumptions except full affine span. Let $X$ and
$\dot X$ contain the activity patterns and their velocities in
rows. With $H=I_N-\mathbf{1}\mathbf{1}^\top/N$, define
\[
 A=HX,\quad E=H\dot X,\quad B=AW,\quad F=EW,\quad
 R=I_N-AA^\dagger,\quad \Pi=B^\dagger B.
\]
Here $\dagger$ denotes the Moore--Penrose inverse
\cite{Penrose1955}. The orthogonal projector $R$ maps onto the
orthogonal complement of the column space of $A$. The projector
$\Pi$ acts in readout space, projecting onto the row space of
$B$, namely $V=\operatorname{span}\{z_i-z_j\}_{i,j}$.
We claim that
\begin{equation}
 \exists\,\dot W\ \text{with}\ \dot P=0
 \quad\Longleftrightarrow\quad RF\Pi=0.
 \label{eq:projected-test}
\end{equation}
Indeed, $Y=F+A\dot W$ is the velocity of the centred readout
configuration. At fixed sensitivity,
Proposition~\ref{prop:invariancia-instantania} and positivity
of the off-diagonal distances make $\dot P=0$ equivalent to
stationarity of all squared distances. Writing $D^{(2)}$ for
the matrix with entries $d_{ij}^2$, we have
$BB^\top=-HD^{(2)}H/2$. Conversely, each squared distance is
the sum of the two corresponding diagonal Gram entries minus
twice the cross entry. Thus stationarity is equivalent to
\[
 YB^\top+BY^\top=0.
\]
Left multiplication by $R$ gives $RFB^\top=0$, since
$RA=RB=0$. This is equivalent to $RF\Pi=0$ because $B^\top$
and $\Pi$ have the same column space. Conversely, if
$RF\Pi=0$, take
\[
 \dot W=-A^\dagger F\Pi.
\]
Then $Y=F(I_d-\Pi)$, so $YB^\top=0$ and the Gram matrix
is stationary.

Finally, $RF\Pi=0$ means that $F\Pi=AL^\top$ for some $L$.
Undoing the centring gives
\begin{equation}
 \Pi W^\top\dot x_i=Lx_i+b
 \qquad\text{for all }i.
 \label{eq:lower-dimensional-compensation}
\end{equation}
At full affine span $\Pi=I_d$, giving
Proposition~\ref{prop:compensacio-lector}. In lower dimension,
relative velocities perpendicular to $V$ have zero inner
product with every separation vector and hence do not affect
distances to first order.

\paragraph{Affine dependencies.}
We show that the affine criterion
\eqref{eq:criteri-compensacio-afi} is equivalent to requiring
every affine dependency among the activity patterns $x_i$
to hold among their projected drift vectors
$y_i=W^\top\dot x_i$.
This is a standard affine interpolation condition and a
special case of linear matrix solvability \cite{Penrose1955}.
We give a direct proof below.

If $y_i=Lx_i+b$, then any coefficients satisfying
$\sum_i\alpha_i=0$ and $\sum_i\alpha_i x_i=0$ also satisfy
\[
 \sum_i\alpha_i y_i
 =
 L\sum_i\alpha_i x_i+b\sum_i\alpha_i
 =
 0.
\]
Conversely, suppose that every affine dependency among the
$x_i$ also holds among the $y_i$. On
$U=\operatorname{span}\{x_i-x_0:i=1,\ldots,m\}$, define
\[
 T\!\left(\sum_{i=1}^{m}\beta_i(x_i-x_0)\right)
 =
 \sum_{i=1}^{m}\beta_i(y_i-y_0).
\]
This map is well defined: if the argument is zero, choosing
$\alpha_i=\beta_i$ for $i\geq1$ and
$\alpha_0=-\sum_{i=1}^{m}\beta_i$ gives an affine dependency
among the $x_i$, so the corresponding sum of $y_i$ is also
zero. The map $T$ is linear and can be extended to a linear
map $L:\mathbb R^n\to\mathbb R^d$. Taking $b=y_0-Lx_0$
then gives $y_i=Lx_i+b$ for every $i$.

If the $x_i$ are affinely independent, their only affine
dependency is trivial, so this condition holds for any
assignment of the $y_i$. Such independence requires $m\leq n$.
Consequently, unrestricted readout adaptation can compensate
any projected drift to first order on an affinely independent
stimulus configuration. Under the compensation proposition's
assumptions, a violation of any affine dependency obstructs
compensation.

\paragraph{Variable sensitivity.}
For a prescribed $\dot\lambda$, let
$c=-\dot\lambda/(\rho\lambda)$. Replacing a weight velocity
$\dot W$ by $\dot W+cW$ adds $cz_i$ to the velocity of each
readout representation. For each pair, this adds
\[
 \frac{(z_i-z_j)^\top c(z_i-z_j)}
      {\|z_i-z_j\|^2}
 =c
\]
to the relative rate of distance change $\dot d_{ij}/d_{ij}$.
Thus, if $\dot W$ preserves all distances to first order at
fixed sensitivity, $\dot W+cW$ satisfies
Eq.~\eqref{eq:compensacio-lector} for the prescribed
$\dot\lambda$. Conversely, subtracting $cW$ from any solution
for that $\dot\lambda$ gives a solution at fixed sensitivity.
Allowing sensitivity to vary therefore leaves the existence
criterion unchanged: Eq.~\eqref{eq:criteri-compensacio-afi}
applies at full affine span, and
Eq.~\eqref{eq:lower-dimensional-compensation} applies in
lower dimension.

\paragraph{A direct test for finite recovery.}
For Proposition~\ref{prop:finite-recovery}, apply the
affine-dependency argument above with $x_i=x_i^{(2)}$ and
$y_i=z_i^{(1)}$. Let $X_2$ and $Z_1$ contain the corresponding
row vectors. Centring Eq.~\eqref{eq:finite-recovery}
eliminates the translation. Conversely, equality of centred
configurations determines the uncentred ones up to translation.
Thus exact recovery is equivalent to
\[
 \operatorname{col}(HZ_1)
 \subseteq
 \operatorname{col}(HX_2),
\]
where $\operatorname{col}(M)$ denotes the linear subspace
spanned by the columns of $M$. When this inclusion holds,
one solution is
\[
 W_2=(HX_2)^\dagger HZ_1.
\]
This construction does not require a correspondence between
individual neurons across configurations.

\subsection*{A6. When recovery and local compensation differ}

Let $u=(-1,0,1)^\top$ and $v=(1,-2,1)^\top$. These are
orthogonal centred vectors. In both examples, the initial
scalar readout configuration is $u$, the centred activity
matrix is $A(t)$, and sensitivity and exponent are fixed.
By Proposition~\ref{prop:finite-recovery}, exact recovery
at $t$ is possible precisely when
$u\in\operatorname{col}(A(t))$.

\paragraph{Exact recovery without local compensation.}
Let $A(t)=[u+tv,\ tv]$ and $W_0=(1,0)^\top$.
The weights $(1,-1)^\top$ recover $u$ at every $t$.
However, $\dot A(0)W_0=v$ lies outside
$\operatorname{col}(A(0))=\operatorname{span}\{u\}$.
No finite weight velocity from $W_0$ preserves the
probabilities to first order. For $t\ne0$, the two columns
are independent, forcing the second weight to jump from
zero to $-1$ to recover $u$. A reflected target $-u$ also
requires a jump.

\paragraph{Local compensation without exact recovery.}
Let $A(t)=u+t^2v$ and $W_0=1$. Since $\dot A(0)=0$,
the fixed readout preserves all probabilities to first order.
For any $t\ne0$, the single column of $A(t)$ is not
proportional to $u$. No choice of weight recovers the initial
response matrix.

\paragraph{The role of constant rank.}
Suppose $A(t)$ is differentiable with locally constant rank
and the initial target $B_0=A(0)W_0$ is recoverable at every
nearby time. Then
\[
 W(t)=W_0+A(t)^\dagger\bigl(B_0-A(t)W_0\bigr)
\]
is differentiable by the constant-rank pseudoinverse theorem
\cite{GolubPereyra1973}. It starts at $W_0$ and satisfies
$A(t)W(t)=B_0$ because each column of the residual belongs to
$\operatorname{col}(A(t))$. Thus the first example relies on
a change of rank. Recovery at a single later time provides
no such path.

Use the notation of Appendix~A5 at $t=0$, with
$A=A(0)$ and $E=\dot A(0)$. Constant neural rank also
clarifies when the projection in Eq.~\eqref{eq:projected-test}
matters. Differentiating $AA^\dagger A=A$ and multiplying
by $R$ on the left gives
\[
 RE(I-A^\dagger A)=0.
\]
Since $AW(I_d-\Pi)=0$, we have $RF(I_d-\Pi)=0$.
The same identity determines whether readouts with identical
initial centred outputs can differ in local compensability.
Their difference $D$ satisfies $AD=0$. At locally constant
rank, $RED=0$, so both readouts give the same value of
$RF\Pi$ even when their fixed-weight output velocities
differ. A change in neural rank is therefore necessary
for their local compensability criteria to disagree.

At locally constant rank, the conditions $RF\Pi=0$ and
$RF=0$ are therefore equivalent. If the neural rank changes,
take $A(t)=[u,tv]$ and $W=I_2$. At zero the readout spans
a line, $RF\ne0$ and $RF\Pi=0$. The new coordinate contributes
$t^2(v_i-v_j)^2$ to each squared distance, leaving all first
derivatives zero.

\end{document}